\documentclass[%
 reprint,
 amsmath,amssymb,
 aps,
prb,
]{revtex4-2}

\usepackage{graphicx}
\usepackage{dcolumn}
\usepackage{bm}
\usepackage[dvipsnames]{xcolor}
\usepackage[draft]{changes}
\usepackage{siunitx}
\usepackage{tikz}
\usepackage{multirow}
\usepackage[colorlinks=true,linkcolor=BlueViolet,citecolor=blue,urlcolor=blue]{hyperref}
\usepackage{glossaries}

\DeclareSIUnit\Angstrom{\text{\AA}}
\glsdisablehyper
\definechangesauthor[name={Sakshi}, color=blue]{S}

\begin{document}

\title{Interlayer-potential-induced Quasi-Half-Valley Metal state in Antiferromagnetic \\ Cr$_2$NSCl MXene Bilayer}

\author{Sakshi Goel}
\author{Arti Kashyap}
\email{arti@iitmandi.ac.in}
\affiliation{School of Physical Sciences, Indian Institute of Technology Mandi, Himachal Pradesh, India 175075}

\date{\today}

\begin{abstract}
In this work, we investigate the electronic, magnetic, and valley-dependent properties of monolayer and bilayer Janus Cr$_2$NSCl MXene using first-principles calculations. The monolayer Cr$_2$NSCl exhibits an $A$-type antiferromagnetic (AFM) ground state with out-of-plane magnetization. The Janus structure breaks the combined $PT$ symmetry, leading to significant spin-split bands and a half-semiconductor electronic state. With spin–orbit coupling (SOC), broken time-reversal symmetry and out-of-plane magnetization lift the conduction-band valley degeneracy, resulting in a spontaneous valley splitting of 33~meV. This valley splitting gives rise to the anomalous valley Hall (AVH) effect under electron doping and an in-plane electric field. The bilayer retains the AFM ground state with out-of-plane magnetization. However, the layer-dependent electrostatic potential associated with the intrinsic out-of-plane electric field drives the system into a quasi-half-valley-metal (QHVM) state, with a valley splitting of 40 meV. The valley-dependent properties and QHVM state of the bilayer are further found to be sensitive to strain: the AVH effect persists under 3\% tensile strain but is suppressed under compressive strain exceeding 1\%. Our results demonstrate the realization of the AVH effect in both monolayer and bilayer antiferromagnetic Cr$_2$NSCl and establish the QHVM state as a possible electronic state in antiferromagnetic materials.

\end{abstract}

\maketitle


\section{Introduction}

The valley, associated with degenerate but inequivalent energy extrema in the Brillouin zone, provides an additional degree of freedom for information processing beyond charge and spin~\cite{DiXiao2007, Schaibley2016, Giovanni2020}. Its potential for valley-based electronics has attracted considerable interest in two-dimensional (2D) hexagonal materials, where the momentum-space separation between the $\mathrm{K}$ and $\mathrm{-K}$ valleys can suppress intervalley scattering~\cite{DiXiao2012}. In systems that break spatial inversion ($P$) symmetry while preserving time-reversal ($T$) symmetry, the two valleys remain degenerate. As a result, they lack spontaneous valley polarization and require external stimuli, such as optical pumping, external magnetic fields, or magnetic proximity effects, to induce valley polarization or lift this degeneracy~\cite{Mak2012, MacNeill2015, MPENorden2019}.
In contrast, ferrovalley semiconductors (FVS) with out-of-plane magnetization and broken spatial inversion (${P}$) symmetry can exhibit spontaneous valley polarization through the combined effect of exchange interactions and spin–orbit coupling (SOC)~\cite{TongFVS2016, Nb3I8peng2020, FVSLaBr219, FVSVSi2P421, CrOX22, cr2csf, Cr2coffeng22, FVSvoloshina26}. The resulting valley polarization can give rise to the anomalous valley Hall (AVH) effect, characterized by a finite net charge Hall current when the Fermi level lies between the $\mathrm{K}$ and $\mathrm{-K}$ valleys.

Compared with FVS, 2D antiferromagnets (AFM) offer potential advantages, including negligible stray fields, stability against external magnetic perturbations and ultrafast spin dynamics in the terahertz ($\text{THz}$) regime~\cite{Jungwirth2016, Chen2024}. Therefore, extending the AVH effect to AFMs is of particular interest. 
However, in centrosymmetric antiferromagnets that preserve combined space-inversion and time-reversal symmetry ($PT$), each electronic state is degenerate with its opposite-spin partner at the same momentum, $\varepsilon_{\uparrow}(\mathrm{k}) = \varepsilon_{\downarrow}(\mathrm{k})$, and Berry curvature vanishes everywhere~\cite{Sandongguo24, Fe2COH225, sajjan23}. These constraints prohibit spin splitting and a finite intrinsic AVH effect in AFM systems. An external out-of-plane electric field can break $PT$ symmetry by inducing a layer-dependent electrostatic potential, but external gating may increase device complexity~\cite{CrOX22}. 

Thanks to the experimental realization of MoSSe~\cite{Zhang2017mosse}, Janus engineering offers an alternative route to breaking $PT$ symmetry intrinsically by introducing asymmetric chemical terminations on opposite sides of a 2D AFM magnetic structure. This structural asymmetry can generate an electric potential difference between magnetic sublattices, a mechanism referred to as electric potential-difference antiferromagnetism (EPD-AFM)~\cite{Guospinsplitting2023, Cr2CHClliang2024}. In bilayer systems, the resulting potential asymmetry can also produce layer-dependent energy shifts in the electronic band structure, providing an additional means of controlling their electronic and valley properties~\cite{Khushboo2025vsse, GdBrIyue25, gdi2biyuqi26}. These developments motivate exploration of Janus materials as potential platforms for realizing the AVH effect in 2D antiferromagnets.

Among 2D materials, MXenes, with the general formula $M_{n+1}X_n T_x$ ($n=1$--$4$, where $M$ is an early transition metal, $X$ is C or N, and $T_x$ denotes surface terminations), constitute a versatile materials class owing to their tunable composition and surface chemistry~\cite{Dihingia2022, Naguib2021}. Recent studies have explored the anomalous valley Hall (AVH) effect in Janus MXene monolayers and bilayers; however, investigations have predominantly focused on carbide MXenes ($X = \text{C}$), leaving nitride-based counterparts less explored~\cite{petr2021, cr2ch2biwang25, Cr2CHClliang2024, Cr2coffeng22, cr2csf, cr2chfbiqianwei26, Hfcr2C2H226, Sandongguo24}. In this work, we present a first-principles investigation of the electronic, magnetic, and valley properties of monolayer and bilayer Janus nitride MXene Cr$_2$NSCl. We find that monolayer Cr$_2$NSCl exhibits an $A$-type antiferromagnetic ground state with significant spin-splitting and an AVH response. In contrast, the bilayer exhibits an AFM ground state hosting a quasi-half-valley metal (QHVM) state. In this state, electron and hole carriers coexist, but valley polarization is confined to only one carrier type~\cite{QHVMsan23, QHVMjia2024}. To see the robustness of the AVH effect and QHVM state, we further investigate the effects of strain on the magnetic, electronic and valley properties of bilayer Cr$_2$NSCl. The detailed results for the monolayer and bilayer are explained in Sec.~\ref{Subs:III(A)} and ~\ref{Subs:III(B)}, respectively.

\section{Methodology}
The structural, electronic, and magnetic properties of Janus Cr$_2$NSCl monolayers and bilayers were investigated using density functional theory (DFT) as implemented in the Vienna~\textit{Ab initio} Simulation Package (VASP)~\cite{Kresse1996, Kresse1996PW}. The electron-ion interaction was described using the projector augmented wave (PAW) method~\cite{Kresse1996UP}, with a plane-wave energy cutoff of 520 eV. Exchange-correlation effects were treated within the generalized gradient approximation (GGA) using the Perdew-Burke-Ernzerhof (PBE) functional~\cite{Perdew1996}. To properly account for the localized nature of Cr-3$d$ electrons, the DFT+$U$ approach proposed by Dudarev~\textit{et al}.~\cite{Dudarev1998} was employed, with an effective Hubbard parameter of $U=3.0$ eV following previous studies~\cite {GutierrezOjeda2023cr2n, Junjie2016}. A vacuum layer of 15~\AA~was introduced along the out-of-plane direction to eliminate spurious interactions between periodic images. For bilayer Cr$_2$NSCl, van der Waals interactions were included using Grimme's DFT-D3 dispersion correction~\cite{Grimme2010}. Geometry optimizations were carried out until the Hellmann-Feynman forces on each atom were smaller than 5~meV/\AA, and the total energy convergence criterion was set to $10^{-6}$ eV. Brillouin-zone integrations were sampled with a $\Gamma$-centred $\mathrm{k}$-point mesh of size $14\times14\times1$. The dynamical stability was examined by calculating the phonon spectra using the finite-displacement method as implemented in the PHONOPY package~\cite{Togo2023} with a $3\times3\times1$ supercell. To address the relativistic effect, spin-orbit coupling (SOC) is considered in the calculations. The Berry curvatures for the monolayer and bilayer are computed from the calculated wave functions using Fukui’s method, as implemented in the VASPBERRY~\cite{berry1, berry2}, and the intrinsic anomalous Hall conductivity (AHC) is evaluated using the WANNIER90~\cite{wannier90}.

\section{Results and Discussion}

\begin{figure}
    \centering
\includegraphics[width=8.0cm,clip]{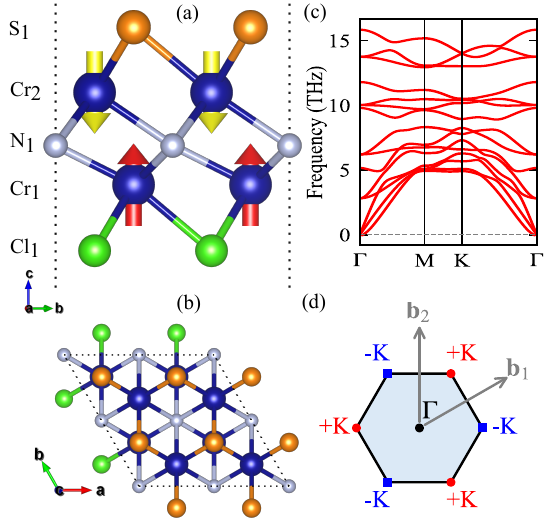}
\caption{(a), (b) Side and top views of the Cr$_2$NSCl crystal structure. The upward and downward arrows represent the spin-up and spin-down orientations, respectively, for the AFM1 state. (c) Phonon spectrum. (d) Two-dimensional (2D) Brillouin zone showing the reciprocal lattice vectors and high-symmetry $\mathbf{k}$ points.}
\label{fig:mono1}
\end{figure}

\subsection{Electronic Structure and Valley Physics of Monolayer}\label{Subs:III(A)}
Figure~\ref{fig:mono1}(a) and~\ref{fig:mono1}(b) show the front and top views of the Janus Cr$_2$NSCl monolayer crystal structure, in which a Cr$_2$N layer is functionalized by Cl and S atoms on opposite surfaces. Each unit cell of Cr$_2$NSCl
contains two Cr atoms, one N, one S, and one Cl atom, which are stacked in the sequence Cl-Cr-N-Cr-S. Therefore, Cr$_2$NSCl MXene exhibits intrinsic broken inversion symmetry. It exhibits a hexagonal lattice structure characterized by the P3m1 space group. To identify the preferred magnetic ground state configuration of monolayer Cr$_2$NSCl, we analyzed a ferromagnetic (FM) and three antiferromagnetic (AFM) states~\cite{Cr2coffeng22} [see Fig.~S1 of the Supplemental Material]. Since AFM2 and AFM3 involve larger magnetic periodicity, they were calculated using a $2\times2\times1$ supercell. Monolayer Cr$_2$NSCl prefers the AFM1 ordering as its ground state, characterized by FM alignment within the intralayer and AFM alignment between interlayers ($A$-type AFM state~\cite{Cr2CHClliang2024}). It is energetically lower than the FM, AFM2, and AFM3 configurations by 190~meV, 205~meV, and 164~meV, respectively. The optimized lattice constant of Cr$_2$NSCl MXene is $3.228$~\AA. In the AFM1 state, Cr atoms carry local magnetic moments of  $\mathrm{Cr_1}=+3.05~\mu_\mathrm{B}$ and $\mathrm{Cr_2}=-3.16~\mu_\mathrm{B}$, resulting in a nearly compensated total magnetic moment of $0.01~\mu_\mathrm{B}$/formula unit, where~$\mu_\mathrm{B}$ is the Bohr magneton. As shown in Fig.~\ref{fig:mono1}(c), the absence of negative frequencies in the phonon dispersion plot confirms the dynamical
stability of monolayer Cr$_2$NSCl. We next investigated the preferred magnetization direction by evaluating the magnetic anisotropy energy (MAE), defined as MAE = $E_{[100]}$-$E_{[001]}$, where $E_{[100]}$ and $E_{[001]}$ are the total energies for in-plane and out-of-plane magnetization, respectively. The calculated MAE of $30$~\si{\micro\electronvolt} suggests an out-of-plane magnetization orientation in the Janus Cr$_2$NSCl monolayer. Such an out-of-plane magnetization supports a spontaneous valley polarization as discussed later. 

\begin{figure}
    \centering
\includegraphics[width=8.0cm,clip]{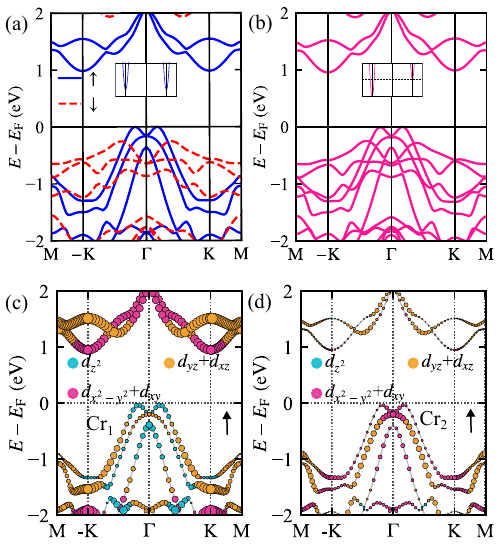}
\caption{Band structures of monolayer Cr$_2$NSCl MXene (a) without and (b) with considering spin-orbit coupling (SOC). Orbital-resolved band structures of Cr$_2$NSCl without SOC projected on the d orbitals of (c) Cr$_1$ and (d) Cr$_2$ atoms. The solid blue and dashed red lines in (a) represents spin-up and spin-down channels, respectively. The bands in (c) and (d) correspond to spin-up states only. The Fermi level is set to the valence band maximum.}
\label{fig:monoband}
\end{figure}

Figures~\ref{fig:monoband}(a) and~\ref{fig:monoband}(b) show the band structures of monolayer Cr$_2$NSCl without and with spin-orbit coupling (SOC) for the magnetization direction along the positive z direction, respectively. In the AFM1 state [Fig.~\ref{fig:mono1}(a)], the magnetic ordering breaks both time-reversal ($T$) and inversion ($P$) symmetry~\cite{cr2csf}. Moreover, the asymmetric S and Cl functional groups induce a built-in electric field, breaking the combined $PT$ symmetry and resulting in spin-split bands satisfying $\varepsilon(\mathrm{k},\uparrow)\neq\varepsilon(\mathrm{k},\downarrow)$~\cite{Cr2CHClliang2024}. Therefore, the spin-up and spin-down channels are substantially separated in energy for monolayer Cr$_2$NSCl [see Fig.~\ref{fig:monoband}(a)]. Since the valence-band maximum (VBM) and conduction-band minimum (CBM) originate from the same spin channel, monolayer Cr$_2$NSCl can be classified as a half-semiconductor~\cite{JunjieHSAfm2015}. The monolayer exhibits indirect band gaps of $0.96$~eV and $2.3$~eV for the spin-up and spin-down channels, respectively. Without SOC, the CBM is located at the $\mathrm{-K}$ and $\mathrm{K}$ points, giving rise to two energetically degenerate valleys, which are mainly contributed by $d_{x^{2}-y^{2}}$ and $d_{xy}$ orbitals of the Cr$_1$ atom as shown in Figs.~\ref{fig:monoband}(c) and~\ref{fig:monoband}(d). Upon inclusion of SOC [Fig.~\ref{fig:monoband}(b)], the valley degeneracy is lifted, with the valley at $\mathrm{-K}$ shifting downward, whereas the valley at $\mathrm{K}$ shifts upward, resulting in a spontaneous valley splitting of $33$~meV in the conduction band. 

\begin{figure}
    \centering
\includegraphics[width=8.0cm,clip]{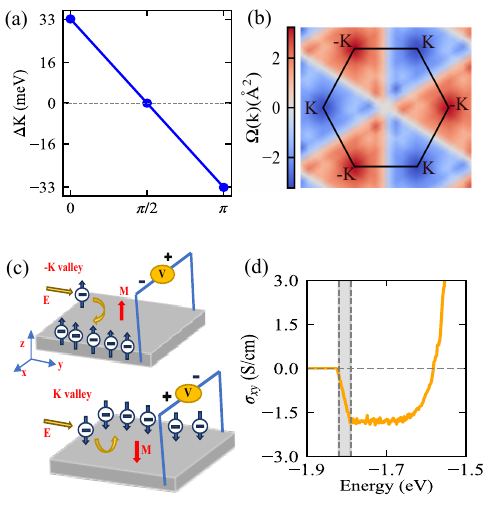}
\caption{(a) Valley splitting ($\Delta \mathrm{K}=E^{\mathrm{K}}-E^{\mathrm{-K}}$) as a function of the magnetization direction. The cases $0$, $\pi/2$, and $\pi$ on x-axis correspond to the magnetization direction along $+z$, in-plane, and $-z$, respectively. (b) Berry-curvature distribution in the two-dimensional Brillouin zone of monolayer Cr$_2$NSCl. (c) Schematic of the anomalous valley Hall (AVH) effect in the electron-doped system for magnetization along $+z$ and $-z$. The minus signs denote electrons, while upward and downward arrows represent spin-up and spin-down carriers, respectively. (d) Anomalous Hall conductivity (AHC) of monolayer Cr$_2$NSCl. The shaded region indicates the energy interval between the $\mathrm{-K}$ and $\mathrm{K}$ valleys of the lowest conduction band.}
\label{fig:mono3}
\end{figure}

Figure~\ref{fig:mono3}(a) presents the valley splitting, $\Delta{\mathrm{K}}=E^{\mathrm{K}}-E^{\mathrm{-K}}$, for different magnetization directions characterized by the polar angle $\theta$, measured with respect to the out-of-plane $+z$ axis. Here, $\theta=0$, $\pi/2$, and $\pi$, correspond to magnetization along $+z$, in-plane, and $-z$ directions, respectively. When the magnetization reverses from $+z$ to $-z$ ($\theta=\pi$), the valley splitting reverses: the $\mathrm{-K}$ valley shifts upward and the $\mathrm{K}$ valley shifts downward, while the magnitude of the valley splitting remains unchanged. In contrast, when the magnetization lies in the plane ($\theta=\pi/2$), no valley splitting is observed. 

To elucidate the role of the magnetization direction in determining the valley splitting, we consider the SOC Hamiltonian in the form~\cite{SOC12015, SOC22019}:
$\hat{H}_{\mathrm{SOC}} =\lambda\hat{L}\cdot\hat{S}$
where, $\lambda$ is the SOC strength, and $\hat{L}$ and $\hat{S}$ denote the orbital and spin angular-momentum operators, respectively. Owing to the pronounced spin splitting, the conduction-band valleys are from the spin-up states only. Therefore, the contribution from opposite-spin interactions is expected to be negligible~\cite{Nb3I8peng2020, LiSi2021}. We consequently focus on the same-spin component $\hat{H}_{\mathrm{SOC}}^{0}$ in $\hat{H}_{\mathrm{SOC}}$. The $\hat{H}_{\mathrm{SOC}}^{0}$ can be written as

\begin{equation}
\hat{H}_{\mathrm{SOC}}^{0}
=\lambda\hat{S}_{z'}\left(
\hat{L}_{z}\cos\theta+
\tfrac{1}{2}\hat{L}_{+}e^{-i\phi}\sin\theta+
\tfrac{1}{2}\hat{L}_{-}e^{i\phi}\sin\theta
\right).
\label{eq:soc2}
\end{equation}

Here, $\theta$ and $\phi$ denote the polar and azimuthal angles that specify the magnetization direction with respect to the out-of-plane $z$ axis and an in-plane reference direction, respectively. Since monolayer Cr$_2$NSCl exhibits out-of-plane magnetization, we considered, $\theta=0$, and Eq.~\eqref{eq:soc2} reduces to
\begin{equation}
\hat{H}_{\mathrm{SOC}}^{0}=
\lambda\hat{S}_{z'}\hat{L}_{z}.
\label{eq:soc3}
\end{equation}

Since the conduction-band states at the $\mathrm{-K}$ and $\mathrm{K}$ valleys are primarily composed of $d_{x^{2}-y^{2}}$ and $d_{xy}$ orbitals of Cr atoms, we construct the corresponding valley-dependent basis states as
\begin{equation}
\left|\phi^{\tau}\right\rangle=
\frac{1}{\sqrt{2}}
\left(
\left|d_{x^{2}-y^{2}}\right\rangle
+i\tau\left|d_{xy}\right\rangle
\right).
\end{equation}
Here, $\tau=\pm1$ denotes the valley index, with $\tau=+1$ and $\tau=-1$ corresponding to the $\mathrm{K}$ and $\mathrm{-K}$ valleys, respectively. The energy levels of the $\mathrm{K}$ and $\mathrm{-K}$ valleys can then be written as
\begin{equation}
E^{\tau}=
\left\langle\phi^{\tau}\right|
\hat{H}_{\mathrm{SOC}}^{0}
\left|\phi^{\tau}\right\rangle,
\end{equation}
As a result, the valley splitting of the conduction bands is given by
\begingroup
\thickmuskip=3mu 
\medmuskip=2mu   
\begin{equation}
\begin{aligned}
E^{\mathrm{K}}-E^{\mathrm{-K}} = \, & i\langle d_{x^{2}-y^{2}}|\hat{H}_{\mathrm{SOC}}^{0}|d_{xy}\rangle-i\langle d_{xy}|\hat{H}_{\mathrm{SOC}}^{0}|d_{x^{2}-y^{2}}\rangle \\
= &4\alpha,
\label{eq:soc5}
\end{aligned}
\end{equation}
\endgroup

Here, the parameters $\alpha$ is defined as
$\alpha=\lambda
\left\langle d_{x^{2}-y^{2}}\right|
\hat{S}_{z'}
\left|d_{x^{2}-y^{2}}\right\rangle$. To solve the Eq.~\eqref{eq:soc5}, we have used the relations 
$\hat{L}_{z}\left|d_{x^{2}-y^{2}}\right\rangle
=2i\left|d_{xy}\right\rangle$, and 
$\hat{L}_{z}\left|d_{xy}\right\rangle
=-2i\left|d_{x^{2}-y^{2}}\right\rangle$. This shows that when the magnetization direction is out-of-plane, the valley splitting of Cr$_2$NSCl will be $4\alpha$.
However, if the magnetic orientation is in-plane, i.e., $\theta=\pi/2$, then Eq.~\eqref{eq:soc2} reduces to

\begin{equation}
\hat{H}_{\mathrm{SOC}}^{0}
=\lambda\hat{S}_{z'}
\left(
\frac{1}{2}\hat{L}_{+}e^{-i\phi}+\frac{1}{2}\hat{L}_{-}e^{i\phi}
\right)
\label{eq:soc6}
\end{equation}
This result into $E^{\mathrm{K}}-E^{\mathrm{-K}}=0$, which is consistent with Fig.~\ref{fig:mono3}(a). Therefore, out-of-plane magnetization is essential for inducing valley splitting, making perpendicular magnetic anisotropy a key requirement for realizing the anomalous valley Hall (AVH) effect.

Beyond the magnetization-direction dependence of valley splitting, Berry curvature provides further insight into the AVH effect. In hexagonal systems with broken inversion symmetry, the K and -K valleys remain degenerate but exhibit finite Berry curvature with opposite signs, giving rise to the valley Hall effect~\cite{NVHEkamal24, sajjan23janusW}. When time-reversal symmetry is additionally broken by magnetic exchange, the valley degeneracy is lifted, and the Berry-curvature contributions from the two valleys can become unequal in magnitude~\cite{Shileiji2023}. Consequently, under an in-plane electric field, the transverse charge currents from the two valleys no longer cancel completely when the Fermi level lies between the valley extrema. This imbalance results in a finite anomalous valley Hall response, which can be controlled by tuning the Fermi level. 

We next calculate the Berry curvature using the formula~\cite{berry1982}:
\begin{equation}
\Omega_n(\mathrm{k}) =
-\sum_{m\neq n}
\frac{2
\operatorname{Im}
\left[
\left\langle\psi_{n{k}}\right|
\hat{v}_x
\left|\psi_{m{k}}\right\rangle
\left\langle\psi_{m{k}}\right|
\hat{v}_y
\left|\psi_{n{k}}\right\rangle
\right]
}{
\left(E_{n}-E_{m}\right)^2
}.
\label{eq:berry}
\end{equation}
Here, $\hat{v}_x$ and $\hat{v}_y$ are the $x$- and $y$-components of the velocity operator, respectively. $\left|\psi_{n{k}}\right\rangle$ denotes the Bloch state of band $n$ at wave vector ${k}$, and $E_{n}$ represents the corresponding eigenvalue. Figure~\ref{fig:mono3}(b) presents the calculated Berry curvature of monolayer Cr$_2$NSCl as a contour map over the two-dimensional Brillouin zone. At the high-symmetry points $\mathrm{-K}$ and $\mathrm{K}$, the Berry curvature exhibits opposite signs. Under an applied electric field (${E}$), Bloch electrons acquire an anomalous velocity given by 
${v}_{\mathrm{an}} \sim {E}\times\mathrm{\Omega}(\mathrm{k})$~\cite{ReviewXio10}. Upon electron doping, when the Fermi level lies between the $\mathrm{-K}$ and $\mathrm{K}$ valleys, the spin-up electrons in the lower-energy $\mathrm{-K}$ valley acquire an anomalous velocity and accumulate on one boundary of the sample, as illustrated in the upper panel of Fig.~\ref{fig:mono3}(c). On the other hand, upon reversing
the magnetization direction to $-z$, 
the spin-down electrons from the $\mathrm{K}$ valley will accumulate at the opposite side of the sample, as shown in the lower panel of Fig.~\ref{fig:mono3}(c). This transverse accumulation of charge carriers at one edge of the sample can give rise to a measurable charge Hall current as a voltage~\cite{Nb3I8peng2020}. To further investigate this possibility, anomalous Hall conductivity ($\sigma_{xy}$) is calculated by integrating the $\mathrm{\Omega}_n(\mathbf{k})$ over the Brillouin zone, as given by the following equation~\cite{AHCwang2006}
\begin{equation}
\sigma_{xy} =
-\frac{e^{2}}{\hbar}\sum_n
\int_{\mathrm{BZ}}
\frac{d^{2}k}{(2\pi)^{2}}
\,f_n({k})\,\Omega_n({k}),
\label{eq:ahc}
\end{equation}
As shown in Fig.~\ref{fig:mono3}(d), Hall conductivity emerges when the Fermi level is tuned between the CBM valleys at $\mathrm{-K}$ and $\mathrm{K}$, as highlighted by the shaded region. These combined results confirm a spin- and valley-polarized AVH effect in monolayer Cr$_2$NSCl and show its potential for valley-based information storage devices.

\subsection{Electronic Structure and Valley Physics of Bilayer}\label{Subs:III(B)}

\begin{figure}
    \centering
\includegraphics[width=8.0cm,clip]{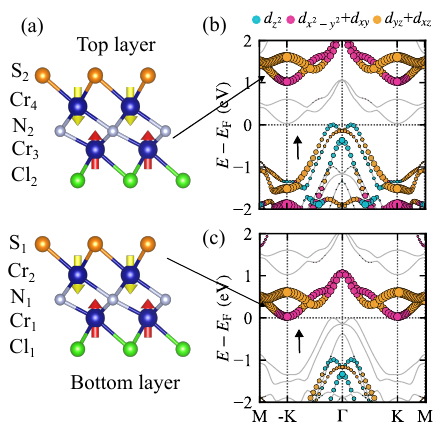}
\caption{(a) Side view of the optimized crystal structure and magnetic ground state of bilayer Cr$_2$NSCl. (b), (c) Orbital-resolved band structures without spin–orbit coupling (SOC), projected onto the Cr-$d$ orbitals of the top and bottom layers, respectively. Panels (b) and (c) show only the spin-up bands.}
\label{fig:bi1}
\end{figure}

We next investigate the thickness dependence of the electronic and valley properties by considering the bilayer Cr$_2$NSCl. The most stable stacking arrangement was identified by varying the relative in-plane positions~\cite{cr2ch2biwang25} of the two layers as shown in Figs.~S2[(a)–(c)] in Supplemental Material, with the aligned configuration being lowest in energy [Fig.~S2(a)]. We then compared four magnetic configurations~\cite{cr2chfbiqianwei26}, FM-FM, FM-AFM, AFM-FM, and AFM-AFM [see Fig.~S3 in Supplemental Material]. The AFM-FM configuration is the ground state, lying approximately $418$~meV, $419$~meV and $0.4$~meV below the FM-FM, FM-AFM and AFM-AFM configurations, respectively. The optimized structure and magnetic ground state are shown in Fig~\ref{fig:bi1}(a), with a lattice parameter of $3.208$~\AA and an interlayer spacing of $3.1$~\AA.  

Figure~S4(a) in the Supplemental Material presents the spin-resolved electronic band structure of bilayer Cr$_2$NSCl without SOC. As discussed before, the Cr$_2$NSCl monolayer is a half-semiconductor with band gaps of approximately 0.96~eV and 2.3~eV in the spin-up and spin-down channels, respectively. Upon bilayer formation, the spin-up gap closes, whereas the spin-down gap is reduced to 1.2~eV, resulting in a half-metallic state. Figures~\ref{fig:bi1}(b) and~\ref{fig:bi1}(c) present the layer- and orbital-resolved band structure for spin-up states to understand this transition. The band structure consists of two nearly identical sets of dispersive bands, each closely resembling that of the isolated monolayer but shifted in energy. The bands associated with the top layer [Fig.~\ref{fig:bi1}(b), identified by the Cr$_3$ and Cr$_4$ projections] remain nearly identical to the monolayer, whereas those associated with the bottom layer [Fig.~\ref{fig:bi1}(c), identified by the Cr$_1$ and Cr$_2$ projections] are shifted toward the valence band. The bottom layer energy shift causes the CBM of the bottom layer to overlap slightly with the VBM of the top layer, thereby eliminating the spin-up states band gap. This observation indicates that the electronic transition is not driven by interlayer hybridization, but instead originates from a layer-dependent energy shift. Since the Cr$_2$NSCl bilayer lacks mirror symmetry and contains distinct S and Cl terminations with different electronegativities, an intrinsic electric polarization and the associated built-in electric field are expected. To visualize this built-in electric field, the planar-averaged electrostatic potential along the out-of-plane ($z$) direction is shown in Fig.~S5 in the Supplemental Material. The bottom layer has a lower electrostatic potential than the top layer, confirming a layer-dependent potential difference and built-in electric field. This intrinsic electric field results in an energy shift of the bottom layer relative to the top layer~\cite{Khushboo2025vsse, cr2ch2biwang25, cr2chfbiqianwei26, GdBrIyue25, gdi2biyuqi26}.

\begin{figure}
    \centering
\includegraphics[width=8.0cm,clip]{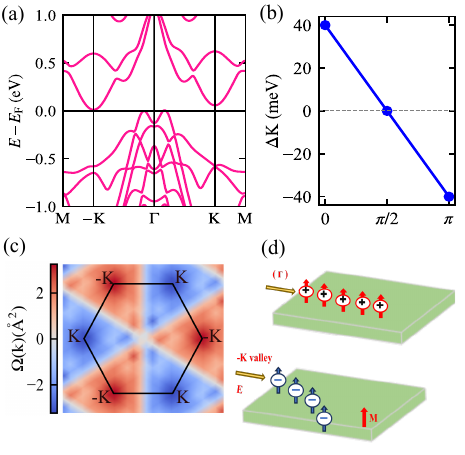}
\caption{(a) Band structures of bilayer Cr$_2$NSCl MXene considering spin-orbit coupling (SOC).(b) Valley splitting ($\Delta \mathrm{K}=E^{\mathrm{K}}-E^{\mathrm{-K}}$) as a function of the magnetization direction. The cases $0$, $\pi/2$, and $\pi$ on x-axis correspond to the magnetization direction along $+z$, in-plane, and $-z$, respectively. (c) Berry-curvature distribution in the two-dimensional Brillouin zone of bilayer Cr$_2$NSCl.(d) Schematic of electron and hole charge carrier separation upon application of the in-plane electric field. The two slabs represent the top and bottom layers, and the $+$ and $-$ signs denote holes and electrons, respectively. }
\label{fig:bi2}
\end{figure}

Moving to the valley-dependent electronic properties of bilayer Cr$_2$NSCl, Fig.~\ref{fig:bi2}(a) presents the band structure calculated with spin–orbit coupling (SOC). Notably, the bilayer exhibits an intriguing quasi-half-valley metallic (QHVM) state, in which the CBM and VBM slightly touch the Fermi level, enabling the coexistence of electron and hole carriers~\cite{QHVMsan23, QHVMjia2024, cr2csf}. More specifically, as shown in Fig.~\ref{fig:bi2}(a), the CBM touches the Fermi level at $\mathrm{-K}$ with a valley splitting ($\Delta \mathrm{K}$) of $40$~meV, and the VBM touches the Fermi level at $\Gamma$ but has no contact with the $\mathrm{K}$ valley. Similar to the monolayer, the bilayer also favors an out-of-plane easy axis with a magnetic anisotropy energy (MAE) of $48$~\si{\micro\electronvolt}. The evolution of \(\Delta \mathrm{K}\) as the magnetization rotates from \(+z\) (\(\theta = 0\)) through the in-plane (\(\theta = \pi/2\)) to the \(-z\) (\(\theta = \pi\)) orientation is shown in Fig.~\ref{fig:bi2}(b), again confirming that out-of-plane magnetization is essential for sustaining valley splitting. Furthermore, the Berry curvature \(\Omega(\mathrm{k})\) exhibits opposite signs and unequal magnitudes around the \(-\mathrm{K}\) and \(\mathrm{K}\) valleys, while vanishing near the \(\Gamma \) point [see Fig.~\ref{fig:bi2}(c)]. Under an in-plane electric field, this finite Berry curvature imparts an anomalous transverse velocity \({v}_{\mathrm{an}}\) to electrons at the \(-\mathrm{K}\) valley (localized in the bottom layer), deflecting them toward one edge of the sample. In contrast, holes at the \(\Gamma \) point (localized in the top layer) experience negligible Berry curvature and thus acquire only the longitudinal group velocity \({v}_{\parallel} = \frac{1}{\hbar}\nabla_{{k}}\varepsilon({k})\) along the applied field, as illustrated in Fig.~\ref{fig:bi2}(d). Consequently, beyond hosting a spin- and valley-polarized AVH effect, bilayer Cr$_2$NSCl can enable simultaneous spatial and layer-selective separation of electron and hole carriers.

\begin{figure}
    \centering
\includegraphics[width=8.0cm,clip]{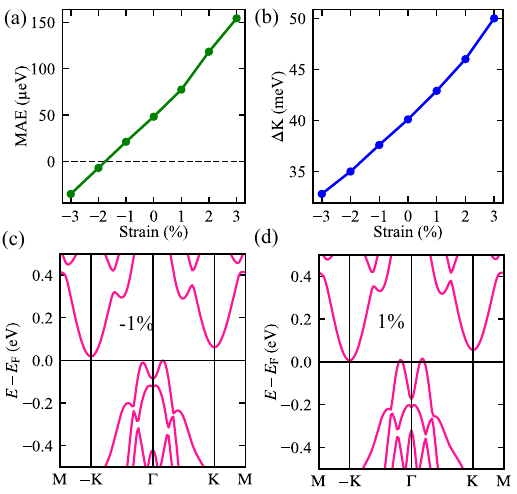}
\caption{ (a) Magnetic anisotropy energy (MAE) and (b) valley splitting for the magnetization direction along the positive
$z$ direction as a function of
strain for bilayer Cr$_2$NSCl, respectively. (c),(d) The band structure of bilayer Cr$_2$NSCl with spin-orbit coupling for $-1$\% and $+1$\% strain.}
\label{fig:bistrain}
\end{figure}

We further examine the robustness of the QHVM state in bilayer Cr$_2$NSCl MXene in terms of strain engineering. Here, biaxial strain is considered, which is defined as $s = (a-a_0)/{a_0}$
where $a$ and $a_0$ represent the lattice constants of
bilayer Cr$_2$NSCl with and without strain, respectively. Figure~S4(b) in the Supplemental Material shows the total energy difference between FM-FM, FM-AFM, AFM-FM, and AFM-AFM configurations under biaxial strain of $-3$\% to $+3$\%. In all cases, AFM-FM remains the ground state with a lower energy difference of 4-5~meV than AFM-AFM. Lastly, we investigate the strain effect on MAE and valley splitting as shown in Figs.~\ref{fig:bistrain}(a) and~\ref{fig:bistrain}(b). Under compressive strain higher than $1$\%, the magnetization orientation is shifted
to in-plane. In this case, the valley polarization disappears as explained for the monolayer case [see Eq.~\eqref{eq:soc6}], thus vanishing
the AVH effect. While for the cases under tensile strain, the out-of-plane magnetization orientation is preserved,
ensuring the AVH effect. Figures.~\ref{fig:bistrain}(a) and~\ref{fig:bistrain}(b) show that under tensile strain, both MAE and valley splitting values increase. To understand the effect of strain on the QHVM state, we analyzed the band structure considering the SOC effect, as shown in Figs.~\ref{fig:bistrain}(c) and~\ref{fig:bistrain}(d) for $-1$\% and $+1$\% strain cases. Under compressive strain, a smaller band gap opens up between the $\mathrm{-K}$ valley and VBM, while under tensile strain, the CBM and VBM overlap increases. This results in the loss of the QVHM state for tensile strain of more than 2\% and for compressive strain cases. These results indicate that strain can modulate the AVH effect and the QVHM state in Cr$_2$NSCl MXene.

\section{Summary}
In summary, we have systematically investigated the
magnetic, electronic, and valley properties of monolayer and bilayer Cr$_2$NSCl MXene. The monolayer exhibits an $A$-type antiferromagnetic ground state. The intrinsic electric field arising from the Janus structure induces spin splitting through the electric-potential-difference-AFM mechanism, resulting in a half-semiconductor state. From a symmetry
perspective, the asymmetric termination breaks the combined $PT$ symmetry, which gives rise to spin-splitting. With SOC, broken time-reversal symmetry and out-of-plane magnetization lift the conduction-band valley degeneracy, leading to a spontaneous valley splitting of 33~meV. Upon electron doping, when the Fermi level is positioned between the two valley extrema, a spin- and valley-polarized Hall conductivity emerges, demonstrating the anomalous valley Hall (AVH) effect. In contrast, the bilayer transitions into a distinct quasi-half-valley metal (QHVM) state. This evolution from the half-semiconductor in the monolayer to the QHVM in the bilayer originates from the layer-dependent electrostatic potential associated with the intrinsic out-of-plane built-in electric field. The bilayer also exhibits the AVH effect and can enable simultaneous spatial and layer-selective separation of electron and hole carriers. Furthermore, its valley-dependent properties and QHVM state are sensitive to strain. The AVH effect persists under 3\% tensile strain but is suppressed by compressive strain exceeding 1\%. Overall, our results demonstrate how intrinsic structural asymmetry, magnetic ordering, interlayer electrostatic effects, and strain collectively govern the valley-dependent properties of Cr$_2$NSCl MXene.

\begin{acknowledgments}
S.G. thanks the Indian Institute of Technology (IIT) Mandi for a Senior Research Fellowship. The authors also acknowledge the National PARAM Supercomputing Facility at C-DAC, India, for computational support.
\end{acknowledgments}

\bibliography{refernces}

@article{Junjie2016,
    author = {He, Junjie and Lyu, Pengbo and Sun, L. Z. and Morales Garc{\'i}a, {\'A}ngel and Nachtigall, Petr},
    title = {High temperature spin-polarized semiconductivity with zero magnetization in two-dimensional {Janus} {MXenes}},
    journal = {Journal of Materials Chemistry C},
    volume = {4},
    number = {27},
    pages = {6500--6509},
    year = {2016},
    issn = {2050-7526},
    doi = {10.1039/c6tc01287f},
    url = {https://doi.org/10.1039/c6tc01287f}
}

@article{sajjan23janusW,
    author = {Sheoran, Sajjan and Phutela, Ankita and Moulik, Ruman and Bhattacharya, Saswata},
    title = {{Manipulation of
Valley and Spin Properties in Two-Dimensional
Janus $\mathrm{WSiGeZ_4}$ ($Z$ = N, P, As) through Symmetry Control}},
    journal = {The Journal of Physical Chemistry C},
    volume = {127},
    number = {23},
    pages = {11396-11406},
    year = {2023},
    month = {06},
    issn = {1932-7447},
    doi = {10.1021/acs.jpcc.3c02819},
    url = {https://doi.org/10.1021/acs.jpcc.3c02819},
}

@article{sajjan23,
    author = {Sheoran, Sajjan and Monga, Sanchi and Phutela, Ankita and Bhattacharya, Saswata},
    title = {{Coupled Spin-Valley,
Rashba Effect, and Hidden Spin
Polarization in $\mathrm{WSi_2N_4}$ Family}},
    journal = {The Journal of Physical Chemistry Letters},
    volume = {14},
    number = {6},
    pages = {1494-1503},
    year = {2023},
    month = {02},
    issn = {1948-7185},
    doi = {10.1021/acs.jpclett.2c03108},
    url = {https://doi.org/10.1021/acs.jpclett.2c03108},
}

@article{FVSvoloshina26,
    author = {Voloshina, Elena and Dedkov, Yuriy},
    title = {{Janus Engineering
of Polar Magnetism and Valley Splitting
in $\mathrm{CuCrP_2}X_6$ ($X$: S, Se) Monolayers}},
    journal = {The Journal of Physical Chemistry Letters},
    volume = {17},
    number = {25},
    pages = {7020-7027},
    year = {2026},
    month = {06}, 
    issn = {1948-7185},
    doi = {10.1021/acs.jpclett.6c01517},
    url = {https://doi.org/10.1021/acs.jpclett.6c01517}
}

@article{petr2021,
    author = {Li, Shuo and He, Junjie and Grajciar, Lukáš and Nachtigall, Petr},
    title = {Intrinsic valley polarization in {2D} magnetic {MXenes}: surface engineering induced spin-valley coupling},
    journal = {Journal of Materials Chemistry C},
    volume = {9},
    number = {34},
    pages = {11132-11141},
    year = {2021},
    month = {09},
    issn = {2050-7526},
    doi = {10.1039/d1tc02837e},
    url = {https://doi.org/10.1039/d1tc02837e},
}

@article{Sandongguo24,
  title = {Large spontaneous valley polarization and anomalous valley {Hall} effect in antiferromagnetic monolayer $\mathrm{Fe_{2}CF_{2}}$},
  author = {Guo, San-Dong and Zhang, Liguo and Zhang, Yiwen and Li, Ping and Wang, Guangzhao},
  journal = {Phys. Rev. B},
  volume = {110},
  issue = {2},
  pages = {024416},
  numpages = {8},
  year = {2024},
  month = {Jul},
  publisher = {American Physical Society},
  doi = {10.1103/PhysRevB.110.024416},
  url = {https://link.aps.org/doi/10.1103/PhysRevB.110.024416}
}

@article{Fe2COH225,
  title = {Inducing spin splitting and anomalous valley {Hall} effect in {A}-type {AFM} $\mathrm{Fe_{2}{C}{OH}_{2}}$ through electric field and {Janus} engineering},
  author = {Phutela, Ankita and Bhattacharya, Saswata},
  journal = {Phys. Rev. Mater.},
  volume = {9},
  issue = {8},
  pages = {L081001},
  numpages = {7},
  year = {2025},
  month = {Aug},
  publisher = {American Physical Society},
  doi = {10.1103/qgys-cb5f},
  url = {https://link.aps.org/doi/10.1103/qgys-cb5f}
}

@article{Hfcr2C2H226,
  title = {Valley polarization and anomalous valley {Hall} effect in double-transition-metal {MXene} $\mathrm{HfCr_{2}C_{2}H_{2}}$},
  author = {Li, Longjun and Wang, Qianwei and Long, Mengqiu and Cai, Mengqiu and Zhao, Yu-Qing and Liu, Biao and Yang, Junliang},
  journal = {Phys. Rev. Mater.},
  volume = {10},
  issue = {7},
  pages = {074411},
  numpages = {8},
  year = {2026},
  month = {Jul},
  publisher = {American Physical Society},
  doi = {10.1103/tngd-wf3v},
  url = {https://link.aps.org/doi/10.1103/tngd-wf3v}
}

@article{MPENorden2019,
  title = {Giant valley splitting in monolayer $\mathrm{WS_2}$ by magnetic proximity effect},
  volume = {10},
  pages = {4163},
  ISSN = {2041-1723},
  url = {http://dx.doi.org/10.1038/s41467-019-11966-4},
  DOI = {10.1038/s41467-019-11966-4},
  number = {1},
  journal = {Nature Communications},
  publisher = {Springer Science and Business Media LLC},
  author = {Norden,  Tenzin and Zhao,  Chuan and Zhang,  Peiyao and Sabirianov,  Renat and Petrou,  Athos and Zeng,  Hao},
  year = {2019},
}

@article{CrOX22,
  title = {Reversible switching of anomalous valley {Hall} effect in ferrovalley {Janus} $1{T}\ensuremath{-}\mathrm{CrO}{X} ({X}=\mathrm{F},\mathrm{Cl},\mathrm{Br},\mathrm{I})$ and the multiferroic heterostructure $\mathrm{CrO}{X}/\mathrm{In_{2}Se_{3}}$},
  author = {Sun, R. J. and Liu, R. and Lu, J. J. and Zhao, X. W. and Hu, G. C. and Yuan, X. B. and Ren, J. F.},
  journal = {Phys. Rev. B},
  volume = {105},
  issue = {23},
  pages = {235416},
  numpages = {9},
  year = {2022},
  month = {Jun},
  publisher = {American Physical Society},
  doi = {10.1103/PhysRevB.105.235416},
  url = {https://link.aps.org/doi/10.1103/PhysRevB.105.235416}
}

@article{FVSVSi2P421,
  title = {Valley-related multiple {Hall} effect in monolayer $\mathrm{VSi_{2}P_{4}}$},
  author = {Feng, Xiangyu and Xu, Xilong and He, Zhonglin and Peng, Rui and Dai, Ying and Huang, Baibiao and Ma, Yandong},
  journal = {Phys. Rev. B},
  volume = {104},
  issue = {7},
  pages = {075421},
  numpages = {7},
  year = {2021},
  month = {Aug},
  publisher = {American Physical Society},
  doi = {10.1103/PhysRevB.104.075421},
  url = {https://link.aps.org/doi/10.1103/PhysRevB.104.075421}
}

@article{FVSLaBr219,
    author = {Zhao, Pei and Ma, Yandong and Lei, Chengan and Wang, Hao and Huang, Baibiao and Dai, Ying},
    title = {Single-layer $\mathrm{LaBr_2}$: {Two}-dimensional valleytronic semiconductor with spontaneous spin and valley polarizations},
    journal = {Applied Physics Letters},
    volume = {115},
    number = {26},
    pages = {261605},
    year = {2019},
    month = {12},
    issn = {0003-6951},
    doi = {10.1063/1.5129311},
    url = {https://doi.org/10.1063/1.5129311},
}

@article{QHVMjia2024,
    author = {Jia, Kang and Dong, Xiao-Jing and Li, Sheng-Shi and Ji, Wei-Xiao and Zhang, Chang-Wen},
    title = {Novel valley character and tunable quasi-half-valley metal state in {Janus} monolayer $\mathrm{VSiGeP_4}$},
    journal = {Physical Chemistry Chemical Physics},
    volume = {26},
    number = {5},
    pages = {4683-4691},
    year = {2024},
    month = {02},
    issn = {1463-9076},
    doi = {10.1039/d3cp05636h},
    url = {https://doi.org/10.1039/d3cp05636h},
}

@article{TongFVS2016,
  title = {Concepts of ferrovalley material and anomalous valley {Hall} effect},
  volume = {7},
  pages = {13612},
  ISSN = {2041-1723},
  url = {http://dx.doi.org/10.1038/ncomms13612},
  DOI = {10.1038/ncomms13612},
  number = {1},
  journal = {Nature Communications},
  publisher = {Springer Science and Business Media LLC},
  author = {Tong,  Wen-Yi and Gong,  Shi-Jing and Wan,  Xiangang and Duan,  Chun-Gang},
  year = {2016},
}

@article{MacNeill2015,
  title = {{Breaking of Valley Degeneracy by Magnetic Field in Monolayer ${\mathrm{MoSe_{2}}}$}},
  author = {MacNeill, David and Heikes, Colin and Mak, Kin Fai and Anderson, Zachary and Korm{\'a}nyos, Andor and Z{\'o}lyomi, Viktor and Park, Jiwoong and Ralph, Daniel C.},
  journal = {Phys. Rev. Lett.},
  volume = {114},
  issue = {3},
  pages = {037401},
  numpages = {5},
  year = {2015},
  month = {Jan},
  publisher = {American Physical Society},
  doi = {10.1103/PhysRevLett.114.037401},
  url = {https://link.aps.org/doi/10.1103/PhysRevLett.114.037401}
}

@article{Mak2012,
  title = {Control of valley polarization in monolayer $\mathrm{MoS_{2}}$ by optical helicity},
  volume = {7},
  ISSN = {1748-3395},
  url = {http://dx.doi.org/10.1038/nnano.2012.96},
  DOI = {10.1038/nnano.2012.96},
  number = {8},
  journal = {Nature Nanotechnology},
  publisher = {Springer Science and Business Media LLC},
  author = {Mak,  Kin Fai and He,  Keliang and Shan,  Jie and Heinz,  Tony F.},
  year = {2012},
  month = June,
  pages = {494–498}
}

@article{DiXiao2012,
  title = {{Coupled Spin and Valley Physics in Monolayers of ${\mathrm{MoS_{2}}}$ and Other Group-VI Dichalcogenides}},
  author = {Xiao, Di and Liu, Gui-Bin and Feng, Wanxiang and Xu, Xiaodong and Yao, Wang},
  journal = {Phys. Rev. Lett.},
  volume = {108},
  issue = {19},
  pages = {196802},
  numpages = {5},
  year = {2012},
  month = {May},
  publisher = {American Physical Society},
  doi = {10.1103/PhysRevLett.108.196802},
  url = {https://link.aps.org/doi/10.1103/PhysRevLett.108.196802}
}

@article{DiXiao2007,
  title = {{Valley-Contrasting Physics in Graphene: Magnetic Moment and Topological Transport}},
  author = {Xiao, Di and Yao, Wang and Niu, Qian},
  journal = {Phys. Rev. Lett.},
  volume = {99},
  issue = {23},
  pages = {236809},
  numpages = {4},
  year = {2007},
  month = {Dec},
  publisher = {American Physical Society},
  doi = {10.1103/PhysRevLett.99.236809},
  url = {https://link.aps.org/doi/10.1103/PhysRevLett.99.236809}
}

@article{Giovanni2020,
  title = {{Electrically Tunable Valley Dynamics in Twisted ${\mathrm{WSe_{2}/WSe_{2}}}$ Bilayers}},
  author = {Scuri, Giovanni and Andersen, Trond I. and Zhou, You and Wild, Dominik S. and Sung, Jiho and Gelly, Ryan J. and B{\'e}rub{\'e}, Damien and Heo, Hoseok and Shao, Linbo and Joe, Andrew Y. and Mier Valdivia, Andr{\'e}s M. and Taniguchi, Takashi and Watanabe, Kenji and Lon{\ifmmode \check{c}\else \v{c}\fi{}}ar, Marko and Kim, Philip and Lukin, Mikhail D. and Park, Hongkun},
  journal = {Phys. Rev. Lett.},
  volume = {124},
  issue = {21},
  pages = {217403},
  numpages = {8},
  year = {2020},
  month = {May},
  publisher = {American Physical Society},
  doi = {10.1103/PhysRevLett.124.217403},
  url = {https://link.aps.org/doi/10.1103/PhysRevLett.124.217403}
}

@article{Schaibley2016,
  title = {Valleytronics in {2D} materials},
  volume = {1},
  pages = {16055},
  ISSN = {2058-8437},
  url = {http://dx.doi.org/10.1038/natrevmats.2016.55},
  DOI = {10.1038/natrevmats.2016.55},
  number = {11},
  journal = {Nature Reviews Materials},
  author = {Schaibley,  John R. and Yu,  Hongyi and Clark,  Genevieve and Rivera,  Pasqual and Ross,  Jason S. and Seyler,  Kyle L. and Yao,  Wang and Xu,  Xiaodong},
  year = {2016},
}

@article{ReviewXio10,
  title = {Berry phase effects on electronic properties},
  author = {Xiao, Di and Chang, Ming-Che and Niu, Qian},
  journal = {Rev. Mod. Phys.},
  volume = {82},
  issue = {3},
  pages = {1959--2007},
  numpages = {0},
  year = {2010},
  month = {Jul},
  publisher = {American Physical Society},
  doi = {10.1103/RevModPhys.82.1959},
  url = {https://link.aps.org/doi/10.1103/RevModPhys.82.1959}
}

@article{QHVMsan23,
  title = {Possible electronic state quasi-half-valley metal in a $\mathrm{VGe_{2}P_{4}}$ monolayer},
  author = {Guo, San-Dong and Tao, Yu-Ling and Guo, Hao-Tian and Zhao, Zhuo-Yan and Wang, Bing and Wang, Guangzhao and Wang, Xiaotian},
  journal = {Phys. Rev. B},
  volume = {107},
  issue = {5},
  pages = {054414},
  numpages = {9},
  year = {2023},
  month = {Feb},
  publisher = {American Physical Society},
  doi = {10.1103/PhysRevB.107.054414},
  url = {https://link.aps.org/doi/10.1103/PhysRevB.107.054414}
}

@article{GdBrIyue25,
    author = {Meng, Yue and Zhang, Chunxiao and Luo, Chaobo and He, Chaoyu and Tang, Chao and Sun, Yuping},
    title = {Tunable layer-polarized anomalous {Hall} effect in two-dimensional {3R}-{GdBrI} bilayer},
    journal = {Applied Physics Letters},
    volume = {126},
    number = {25},
    pages = {252407},
    year = {2025},
    month = {06},
    issn = {0003-6951},
    doi = {10.1063/5.0274775},
    url = {https://doi.org/10.1063/5.0274775},
}

@article{gdi2biyuqi26,
  title = {Universal strategy for spin and valley control: {Electric}-field-induced splitting and anomalous valley {Hall} effect in antiferromagnetic bilayers},
  author = {Liu, Yuqi and Dong, Jianting and Ni, Guangxin and Gao, Guoying},
  journal = {Phys. Rev. B},
  volume = {113},
  issue = {1},
  pages = {014422},
  numpages = {11},
  year = {2026},
  month = {Jan},
  publisher = {American Physical Society},
  doi = {10.1103/6wl8-r9zw},
  url = {https://link.aps.org/doi/10.1103/6wl8-r9zw}
}

@article{cr2chfbiqianwei26,
  title = {{Reversible modulation of valley polarization and modulation of anomalous valley {Hall} effect in two-dimensional {Janus} antiferromagnetic bilayers mediated by interlayer coupling}},
  author = {Wang, Qianwei and Zhao, Yinjie and Li, Longjun and Gao, Jinqi and Cai, Mengqiu and Liu, Biao and Yang, Junliang},
  journal = {Phys. Rev. B},
  volume = {113},
  issue = {17},
  pages = {174412},
  numpages = {7},
  year = {2026},
  month = {May},
  publisher = {American Physical Society},
  doi = {10.1103/jrlj-yd5w},
  url = {https://link.aps.org/doi/10.1103/jrlj-yd5w}
}

@article{cr2ch2biwang25,
  title = {Electrically controlled anomalous valley {Hall} effect in antiferromagnetic bilayer $\mathrm{Cr_{2}CH_{2}}$},
  author = {Wang, Meiling and Li, Shengshi and Wang, Yaping and Dong, Xiaojing and Li, Feng and Ji, Weixiao and Zhang, Changwen},
  journal = {Phys. Rev. B},
  volume = {112},
  issue = {17},
  pages = {174414},
  numpages = {8},
  year = {2025},
  month = {Nov},
  publisher = {American Physical Society},
  doi = {10.1103/mv8w-7svx},
  url = {https://link.aps.org/doi/10.1103/mv8w-7svx}
}

@article{AHCwang2006,
  title = {{Ab initio calculation of the anomalous {Hall} conductivity by Wannier interpolation}},
  author = {Wang, Xinjie and Yates, Jonathan R. and Souza, Ivo and Vanderbilt, David},
  journal = {Phys. Rev. B},
  volume = {74},
  issue = {19},
  pages = {195118},
  numpages = {15},
  year = {2006},
  month = {Nov},
  publisher = {American Physical Society},
  doi = {10.1103/PhysRevB.74.195118},
  url = {https://link.aps.org/doi/10.1103/PhysRevB.74.195118}
}

@article{Nb3I8peng2020,
  title = {Intrinsic anomalous valley {Hall} effect in single-layer $\mathrm{Nb_{3}I_{8}}$},
  author = {Peng, Rui and Ma, Yandong and Xu, Xilong and He, Zhonglin and Huang, Baibiao and Dai, Ying},
  journal = {Phys. Rev. B},
  volume = {102},
  issue = {3},
  pages = {035412},
  numpages = {8},
  year = {2020},
  month = {Jul},
  publisher = {American Physical Society},
  doi = {10.1103/PhysRevB.102.035412},
  url = {https://link.aps.org/doi/10.1103/PhysRevB.102.035412}
}

@article{berry1982,
  title = {{Quantized Hall Conductance in a Two-Dimensional Periodic Potential}},
  author = {Thouless, D. J. and Kohmoto, M. and Nightingale, M. P. and den Nijs, M.},
  journal = {Phys. Rev. Lett.},
  volume = {49},
  issue = {6},
  pages = {405--408},
  numpages = {0},
  year = {1982},
  month = {Aug},
  publisher = {American Physical Society},
  doi = {10.1103/PhysRevLett.49.405},
  url = {https://link.aps.org/doi/10.1103/PhysRevLett.49.405}
}

@article{NVHEkamal24,
  title = {{Nonlinear Valley Hall Effect}},
  author = {Das, Kamal and Ghorai, Koushik and Culcer, Dimitrie and Agarwal, Amit},
  journal = {Phys. Rev. Lett.},
  volume = {132},
  issue = {9},
  pages = {096302},
  numpages = {7},
  year = {2024},
  month = {Feb},
  publisher = {American Physical Society},
  doi = {10.1103/PhysRevLett.132.096302},
  url = {https://link.aps.org/doi/10.1103/PhysRevLett.132.096302}
}

@article{Shileiji2023,
  title = {Anomalous valley {Hall} effect induced by mirror symmetry breaking in transition metal dichalcogenides},
  author = {Ji, Shilei and Yao, Ruijia and Quan, Chuye and Yang, Jianping and Caruso, Fabio and Li, Xing'ao},
  journal = {Phys. Rev. B},
  volume = {107},
  issue = {17},
  pages = {174434},
  numpages = {8},
  year = {2023},
  month = {May},
  publisher = {American Physical Society},
  doi = {10.1103/PhysRevB.107.174434},
  url = {https://link.aps.org/doi/10.1103/PhysRevB.107.174434}
}

@article{LiSi2021,
  title = {Correlation-driven topological and valley states in monolayer $\mathrm{VSi_{2}P_{4}}$},
  author = {Li, Si and Wang, Qianqian and Zhang, Chunmei and Guo, Ping and Yang, Shengyuan A.},
  journal = {Phys. Rev. B},
  volume = {104},
  issue = {8},
  pages = {085149},
  numpages = {7},
  year = {2021},
  month = {Aug},
  publisher = {American Physical Society},
  doi = {10.1103/PhysRevB.104.085149},
  url = {https://link.aps.org/doi/10.1103/PhysRevB.104.085149}
}

@article{SOC22019,
    author = {Whangbo, Myung-Hwan and Xiang, Hongjun and Koo, Hyun-Joo and Gordon, Elijah E. and Whitten, Jerry L.},
    title = {{Electronic and Structural Factors Controlling the Spin Orientations of Magnetic Ions}},
    journal = {Inorganic Chemistry},
    volume = {58},
    number = {18},
    pages = {11854-11874},
    year = {2019},
    month = {09},
    issn = {0020-1669},
    doi = {10.1021/acs.inorgchem.9b00687},
    url = {https://doi.org/10.1021/acs.inorgchem.9b00687},
}

@article{SOC12015,
    author = {Whangbo, Myung-Hwan and Gordon, Elijah
E. and Xiang, Hongjun and Koo, Hyun-Joo and Lee, Changhoon},
    title = {{Prediction of Spin Orientations in Terms of HOMO–LUMO
Interactions Using Spin–Orbit Coupling as Perturbation}},
    journal = {Accounts of Chemical Research},
    volume = {48},
    number = {12},
    pages = {3080-3087},
    year = {2015},
    month = {12},
    issn = {0001-4842},
    doi = {10.1021/acs.accounts.5b00408},
    url = {https://doi.org/10.1021/acs.accounts.5b00408},
}

@article{Cr2coffeng22,
  title = {Valley-dependent properties in two-dimensional $\mathrm{Cr_2COF}$ {MXene} predicted from first principles},
  author = {Feng, Xiangyu and He, Zhonglin and Peng, Rui and Dai, Ying and Huang, Baibiao and Ma, Yandong},
  journal = {Phys. Rev. Mater.},
  volume = {6},
  issue = {4},
  pages = {044001},
  numpages = {8},
  year = {2022},
  month = {Apr},
  publisher = {American Physical Society},
  doi = {10.1103/PhysRevMaterials.6.044001},
  url = {https://link.aps.org/doi/10.1103/PhysRevMaterials.6.044001}
}

@article{Cr2CHClliang2024,
    author = {Liang, Dun-Cheng and Guo, San-Dong and Chen, Shaobo},
    title = {Anomalous valley {Hall} effect in electric-potential-difference antiferromagnetic $\mathrm{Cr_2CHCl}$ monolayer},
    journal = {Applied Physics Letters},
    volume = {125},
    number = {24},
    pages = {242402},
    year = {2024},
    month = {12},
    issn = {0003-6951},
    doi = {10.1063/5.0230417},
    url = {https://doi.org/10.1063/5.0230417},
}

@article{cr2csf,
  title = {Reversible switching of anomalous valley {Hall} effect to quasi-half-valley metal state in two-dimensional magnetic {MXenes}: {A} case study of $\mathrm{Cr_2CSF}$},
  author = {Phutela, Ankita and Bhattacharya, Saswata},
  journal = {Phys. Rev. Mater.},
  volume = {9},
  issue = {5},
  pages = {054002},
  numpages = {7},
  year = {2025},
  month = {May},
  publisher = {American Physical Society},
  doi = {10.1103/PhysRevMaterials.9.054002},
  url = {https://link.aps.org/doi/10.1103/PhysRevMaterials.9.054002}
}

@article{wannier90,
title = {wannier90: {A} tool for obtaining maximally-localised {Wannier} functions},
journal = {Computer Physics Communications},
volume = {178},
number = {9},
pages = {685-699},
year = {2008},
issn = {0010-4655},
doi = {https://doi.org/10.1016/j.cpc.2007.11.016},
url = {https://www.sciencedirect.com/science/article/pii/S0010465507004936},
author = {Arash A. Mostofi and Jonathan R. Yates and Young-Su Lee and Ivo Souza and David Vanderbilt and Nicola Marzari},
}

@article{berry2,
  title = {{Circular Dichroism of Emergent Chiral Stacking Orders in Quasi-One-Dimensional Charge Density Waves}},
  author = {Kim, Sun-Woo and Kim, Hyun-Jung and Cheon, Sangmo and Kim, Tae-Hwan},
  journal = {Phys. Rev. Lett.},
  volume = {128},
  issue = {4},
  pages = {046401},
  numpages = {6},
  year = {2022},
  month = {Jan},
  publisher = {American Physical Society},
  doi = {10.1103/PhysRevLett.128.046401},
  url = {https://link.aps.org/doi/10.1103/PhysRevLett.128.046401}
}

@article{berry1,
  title = {Competing magnetic orderings and tunable topological states in two-dimensional hexagonal organometallic lattices},
  author = {Kim, Hyun-Jung and Li, Chaokai and Feng, Ji and Cho, Jun-Hyung and Zhang, Zhenyu},
  journal = {Phys. Rev. B},
  volume = {93},
  issue = {4},
  pages = {041404(R)},
  numpages = {5},
  year = {2016},
  month = {Jan},
  publisher = {American Physical Society},
  doi = {10.1103/PhysRevB.93.041404},
  url = {https://link.aps.org/doi/10.1103/PhysRevB.93.041404}
}

@misc{Togo2023,
   author = {Atsushi Togo and Laurent Chaput and Terumasa Tadano and Isao Tanaka},
   doi = {10.1088/1361-648X/acd831},
   issn = {1361648X},
   issue = {35},
   journal = {Journal of Physics Condensed Matter},
   month = {9},
   pmid = {37220761},
   publisher = {Institute of Physics},
   title = {Implementation strategies in phonopy and phono3py},
   volume = {35},
   year = {2023},
}

@article{Kresse1996,
   author = {G. Kresse and J. Furthmüller},
   doi = {10.1016/0927-0256(96)00008-0},
   issn = {0927-0256},
   issue = {1},
   journal = {Computational Materials Science},
   month = {7},
   pages = {15-50},
   publisher = {Elsevier},
   title = {Efficiency of ab-initio total energy calculations for metals and semiconductors using a plane-wave basis set},
   volume = {6},
   year = {1996},
}

@article{Dudarev1998,
  title = {Electron-energy-loss spectra and the structural stability of nickel oxide:  An {LSDA+U} study},
  author = {Dudarev, S. L. and Botton, G. A. and Savrasov, S. Y. and Humphreys, C. J. and Sutton, A. P.},
  journal = {Phys. Rev. B},
  volume = {57},
  issue = {3},
  pages = {1505--1509},
  numpages = {0},
  year = {1998},
  month = {Jan},
  publisher = {American Physical Society},
  doi = {10.1103/PhysRevB.57.1505},
  url = {https://link.aps.org/doi/10.1103/PhysRevB.57.1505}
}

@article{Perdew1996,
  title = {Generalized Gradient Approximation Made Simple},
  author = {Perdew, John P. and Burke, Kieron and Ernzerhof, Matthias},
  journal = {Phys. Rev. Lett.},
  volume = {77},
  issue = {18},
  pages = {3865--3868},
  numpages = {0},
  year = {1996},
  month = {Oct},
  publisher = {American Physical Society},
  doi = {10.1103/PhysRevLett.77.3865},
  url = {https://link.aps.org/doi/10.1103/PhysRevLett.77.3865},
}

@article{Kresse1996UP,
  title = {From ultrasoft pseudopotentials to the projector augmented-wave method},
  author = {Kresse, G. and Joubert, D.},
  journal = {Phys. Rev. B},
  volume = {59},
  issue = {3},
  pages = {1758--1775},
  numpages = {0},
  year = {1999},
  month = {Jan},
  publisher = {American Physical Society},
  doi = {10.1103/PhysRevB.59.1758},
  url = {https://link.aps.org/doi/10.1103/PhysRevB.59.1758},
}

@article{Kresse1996PW,
  title = {Efficient iterative schemes for ab initio total-energy calculations using a plane-wave basis set},
  author = {Kresse, G. and Furthm\"uller, J.},
  journal = {Phys. Rev. B},
  volume = {54},
  issue = {16},
  pages = {11169--11186},
  numpages = {0},
  year = {1996},
  month = {Oct},
  publisher = {American Physical Society},
  doi = {10.1103/PhysRevB.54.11169},
  url = {https://link.aps.org/doi/10.1103/PhysRevB.54.11169},
}

@article{Grimme2010,
    author = {Grimme, Stefan and Antony, Jens and Ehrlich, Stephan and Krieg, Helge},
    title = {A consistent and accurate ab initio parametrization of density functional dispersion correction ({DFT}-{D}) for the 94 elements {H}-{Pu}},
    journal = {The Journal of Chemical Physics},
    volume = {132},
    number = {15},
    pages = {154104},
    year = {2010},
    month = {04},
    issn = {0021-9606},
    doi = {10.1063/1.3382344},
    url = {https://doi.org/10.1063/1.3382344},
}

@article{Jungwirth2016,
  title = {Antiferromagnetic spintronics},
  volume = {11},
  ISSN = {1748-3395},
  url = {http://dx.doi.org/10.1038/nnano.2016.18},
  DOI = {10.1038/nnano.2016.18},
  number = {3},
  journal = {Nature Nanotechnology},
  publisher = {Springer Science and Business Media LLC},
  author = {Jungwirth,  T. and Marti,  X. and Wadley,  P. and Wunderlich,  J.},
  year = {2016},
  month = Mar,
  pages = {231–241}
}

@article{Chen2024,
  title = {Emerging Antiferromagnets for Spintronics},
  volume = {36},
  ISSN = {1521-4095},
  url = {http://dx.doi.org/10.1002/adma.202310379},
  DOI = {10.1002/adma.202310379},
  number = {14},
  journal = {Advanced Materials},
  publisher = {Wiley},
  author = {Chen,  Hongyu and Liu,  Li and Zhou,  Xiaorong and Meng,  Ziang and Wang,  Xiaoning and Duan,  Zhiyuan and Zhao,  Guojian and Yan,  Han and Qin,  Peixin and Liu,  Zhiqi},
  year = {2024},
  month = Jan 
}

@Article{JunjieHSAfm2015,
author ={He, Junjie and Zhou, Pan and Jiao, N. and Chen, Xiaoshuang and Lu, Wei and Sun, L. Z.},
title  ={Prediction of half-semiconductor antiferromagnets with vanishing net magnetization},
journal  ={RSC Adv.},
year  ={2015},
volume  ={5},
issue  ={58},
pages  ={46640-46647},
doi  ={10.1039/C5RA05257B},
url  ={http://dx.doi.org/10.1039/C5RA05257B},
}

@article{Khushboo2025vsse,
  title = {Electric field induced half-metallicity in a two-dimensional ferromagnetic Janus {VSSe} bilayer},
  author = {Dange, Khushboo and Shastri, Shivprasad S. and Shukla, Alok},
  journal = {Phys. Rev. B},
  volume = {112},
  issue = {7},
  pages = {075307},
  numpages = {13},
  year = {2025},
  month = {Aug},
  publisher = {American Physical Society},
  doi = {10.1103/1dpx-h69d},
  url = {https://link.aps.org/doi/10.1103/1dpx-h69d}
}

@article{Zhang2017mosse,
author = {Zhang, Jing and Jia, Shuai and Kholmanov, Iskandar and Dong, Liang and Er, Dequan and Chen, Weibing and Guo, Hua and Jin, Zehua and Shenoy, Vivek B. and Shi, Li and Lou, Jun},
title = {{Janus Monolayer Transition-Metal Dichalcogenides}},
journal = {ACS Nano},
volume = {11},
number = {8},
pages = {8192-8198},
year = {2017},
doi = {10.1021/acsnano.7b03186},
URL = { https://doi.org/10.1021/acsnano.7b03186},
}

@Article{Dihingia2022,
author ={Dihingia, Kripa Dristi and Saikia, Swagata and Yedukondalu, N. and Saha, Supriya and Sastry, G. Narahari},
title  ={{2D-Double transition metal MXenes for spintronics applications: surface functionalization induced ferromagnetic half-metallic complexes}},
journal  ={J. Mater. Chem. C},
year  ={2022},
volume  ={10},
issue  ={47},
pages  ={17886-17898},
doi  ={10.1039/D2TC03067E},
url  ={http://dx.doi.org/10.1039/D2TC03067E},
}

@article{Naguib2021,
author = {Naguib, Michael and Barsoum, Michel W. and Gogotsi, Yury},
title = {{Ten Years of Progress in the Synthesis and Development of MXenes}},
journal = {Advanced Materials},
volume = {33},
number = {39},
pages = {2103393},
doi = {https://doi.org/10.1002/adma.202103393},
url = {https://advanced.onlinelibrary.wiley.com/doi/abs/10.1002/adma.202103393},
year = {2021}
}

@article{GutierrezOjeda2023cr2n,
  title = {MXene heterostructures based on $\mathrm{Cr_2C}$ and $\mathrm{Cr_2N}$: evidence of strong interfacial interactions that induce an antiferromagnetic alignment},
  volume = {9},
  ISSN = {2731-6513},
  url = {http://dx.doi.org/10.1007/s41127-023-00068-0},
  DOI = {10.1007/s41127-023-00068-0},
  journal = {Graphene and 2D Materials},
  author = {Gutierrez-Ojeda,  S. J. and Ponce-Pérez,  R. and Guerrero-Sánchez,  J. and Moreno-Armenta,  María G.},
  year = {2024},
  pages = {47–57}
}

@article{Guospinsplitting2023,
  title = {Spontaneous spin splitting in electric potential difference antiferromagnetism},
  author = {Guo, San-Dong and Ang, Yee Sin},
  journal = {Phys. Rev. B},
  volume = {108},
  issue = {18},
  pages = {L180403},
  numpages = {6},
  year = {2023},
  month = {Nov},
  publisher = {American Physical Society},
  doi = {10.1103/PhysRevB.108.L180403},
  url = {https://link.aps.org/doi/10.1103/PhysRevB.108.L180403}
}

\end{document}



\title{Supplemental Material for \\
``Interlayer-potential-induced Quasi-Half-Valley Metal
state in Antiferromagnetic Cr$_2$NSCl MXene Bilayer''}

\author{Sakshi Goel}
\author{Arti Kashyap}
\email{arti@iitmandi.ac.in}
\affiliation{School of Physical Sciences, Indian Institute of Technology Mandi, Himachal Pradesh, India 175075}

\maketitle

\setcounter{figure}{0}
\setcounter{table}{0}
\renewcommand{\thefigure}{S\arabic{figure}}
\renewcommand{\thetable}{S\arabic{table}}

\begin{figure}[h]
    \centering
    \includegraphics[width=0.75\linewidth]{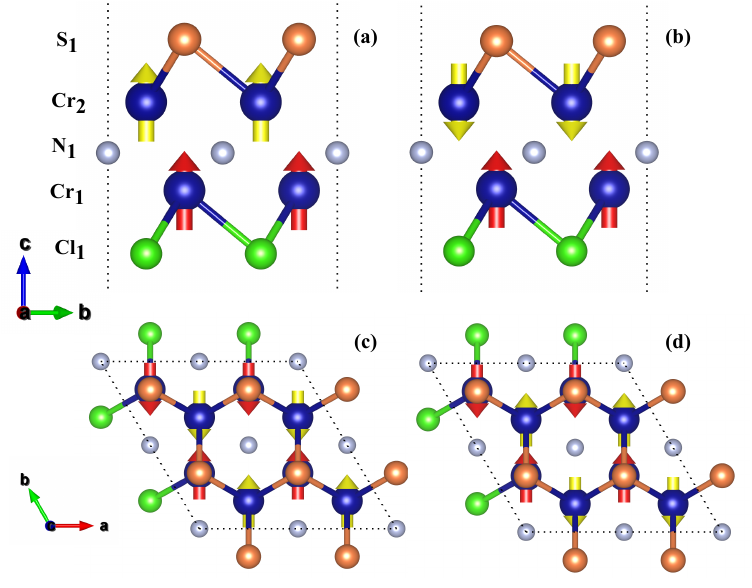}
    \caption{Crystal structures of Cr$_2$NSCl MXene in different magnetic configurations: (a) FM, (b) AFM1, (c) AFM2, and (d) AFM3. The upward and downward arrows denote spin-up and spin-down states, respectively.}
    \label{fig:S1}
\end{figure}

\begin{figure}[h]
    \centering
    \includegraphics[width=0.75\linewidth]{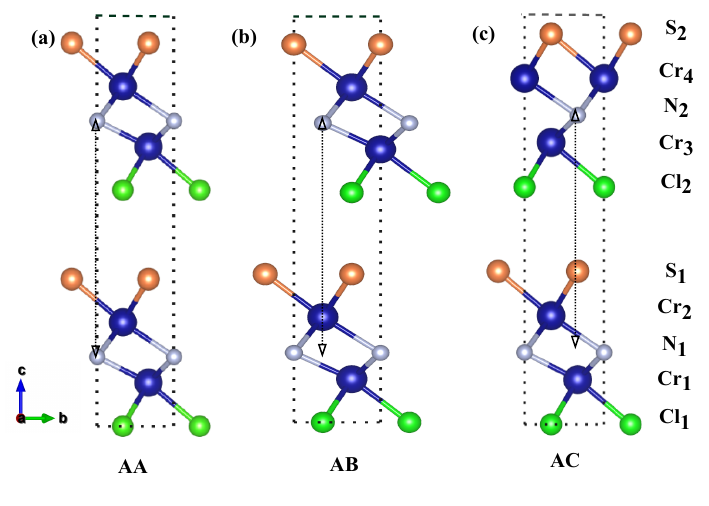}
    \caption{Different stacking arrangements explored to determine the energetically most stable bilayer configuration.}
    \label{fig:S2}
\end{figure}

\begin{figure}[h]
    \centering
    \includegraphics[width=0.75\linewidth]{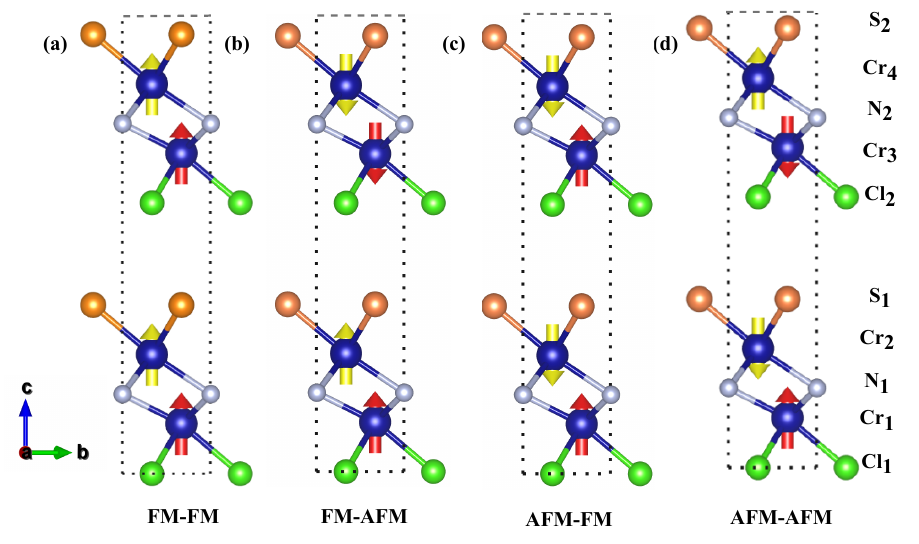}
    \caption{Schematic of the different magnetic configurations considered to determine the magnetic ground state of the bilayer. In this naming convention, the first term (before the hyphen) denotes the intralayer magnetic order, while the second term (after the hyphen) specifies the interlayer magnetic order between the two layers (e.g., \(\mathrm{AFM}\text{-}\mathrm{FM}\) indicates antiferromagnetic intralayer and ferromagnetic interlayer coupling).}
    \label{fig:S3}
\end{figure}

\begin{figure}[h]
    \centering
    \includegraphics[width=0.75\linewidth]{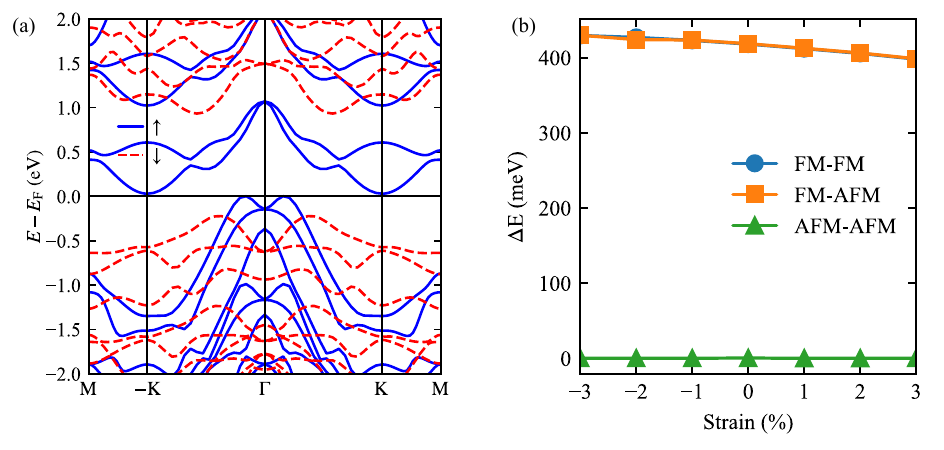}
    \caption{(a) The spin-resolved band structure for bilayer Cr$_2$NSCl. (b) Variation of the total energy difference ($E_i - E_{\mathrm{AFM-FM}} $) with strain, where $i$= FM-FM, FM-AFM, AFM-AFM denote the magnetic configurations illustrated in Fig.~\ref{fig:S3}.}
    \label{fig:S4}
\end{figure}

\begin{figure}[h]
    \centering
    \includegraphics[width=0.75\linewidth]{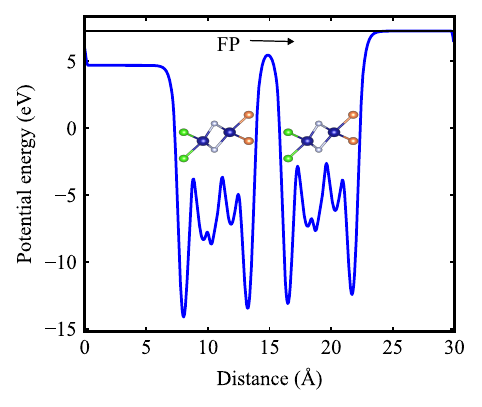}
    \caption{ The planar average
electrostatic potential along the out-of-plane $z$ direction for bilayer Cr$_2$NSCl. }
    \label{fig:S5}
\end{figure}